\documentclass[a4paper, 10pt, twocolumn]{article} 
\usepackage[british]{babel}
\usepackage{microtype}
\usepackage{amsmath,amsfonts,amsthm}
\usepackage[svgnames,table]{xcolor}
\definecolor{GammaDarkGreen}{rgb}{0.113,0.278,0.2745}
\definecolor{GammaCharcoal}{rgb}{0.0706, 0.0706, 0.0706}
\definecolor{GammaRed}{HTML}{B71325}
\definecolor{GammaGreen}{HTML}{004846}
\usepackage{booktabs}
\usepackage{lastpage}
\usepackage{graphicx}
\usepackage{enumitem}
\setlist{leftmargin=*,itemsep=0.4ex,parsep=0ex,topsep=0.8ex,partopsep=0ex}
\setlist[itemize]{label=\color{GammaRed}$\triangleright$}
\usepackage{sectsty}
\chapterfont{\normalfont\Large\color{GammaRed}}
\sectionfont{\normalfont\Large\color{GammaRed}}
\subsectionfont{\normalfont\large\color{GammaCharcoal}}
\subsubsectionfont{\normalfont\normalsize\color{GammaGreen}}

\usepackage{subfig}

\usepackage{caption}
\DeclareCaptionLabelFormat{abbrevfig}{\color{GammaRed}Fig.\ #2}
\DeclareCaptionLabelFormat{abbrevtab}{\color{GammaRed}Tab.\ #2}
\usepackage[pdftex]{hyperref}
\pdftrailerid{}
\hypersetup{colorlinks=true,linkcolor=GammaDarkGreen,citecolor=GammaDarkGreen,filecolor=GammaDarkGreen,urlcolor=GammaDarkGreen}

\addto\extrasenglish{%
}

\usepackage{geometry}
\usepackage[utf8]{inputenc}
\usepackage[T1]{fontenc}
\IfFileExists{nimbusmononarrow.sty}{\usepackage{nimbusmononarrow}}{}
\usepackage{tgheros}
\usepackage{sansmath}
\usepackage{fancyhdr}
\usepackage{titling}

\newcommand{\authorstyle}[1]{{\large\color{GammaCharcoal}#1}}
\newcommand{\institution}[1]{{\footnotesize\itshape\color{GammaDarkGreen}#1\/}}
\newcommand{\onbehalf}[1]{{\large\color{GammaCharcoal}#1}}

\pretitle{%
    \noindent
    \begin{minipage}[t]{0.63\textwidth}\vspace{20pt}
        \LARGE\color{GammaRed}
}

\posttitle{%
    \end{minipage}%
    \hfill
    \begin{minipage}[t]{0.33\textwidth}\vspace{-50pt}
        \raggedleft
        \includegraphics[width=\linewidth]{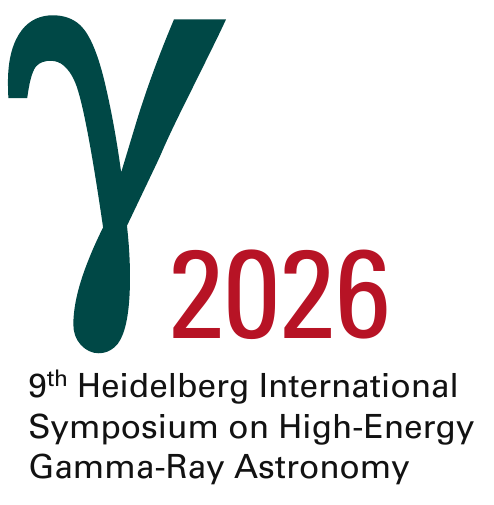}
    \end{minipage}%
}

\preauthor{\color{GammaDarkGreen}}
\postauthor{}
\predate{\begin{flushleft}\large\color{GammaRed}}
\postdate{\par\end{flushleft}}

\usepackage{lettrine}
\usepackage{xstring}
\newcommand{\initial}[1]{\lettrine[lines=2,findent=4pt,nindent=0pt]{\color{GammaRed}\emph{#1}}{}}
\newcommand{\lettrineabstract}[1]{\StrLeft{#1}{1}[\firstletter]\initial{\firstletter}\emph{{\StrGobbleLeft{#1}{1}}}}

\usepackage[backend=bibtex,style=numeric-comp,sorting=none,giveninits=true,citestyle=numeric]{biblatex}
\usepackage[autostyle=true]{csquotes}

\usepackage{lipsum}  % to produce example text only
\usepackage{multirow}
\usepackage{comment}

\title{
    Studying Seyfert galaxies with CTAO
}

\author{
	\authorstyle{J.~Albinet \textcolor{GammaDarkGreen}{\textsuperscript{1}},  E.~Peretti \textcolor{GammaDarkGreen}{\textsuperscript{2,1}}, 
    T.~R.~Caba Pineda \textcolor{GammaDarkGreen}{\textsuperscript{3}}, 
    A.~Chen \textcolor{GammaDarkGreen}{\textsuperscript{4}}, 
    M.~Cerruti \textcolor{GammaDarkGreen}{\textsuperscript{1}},
    E.M.~de Gouveia Dal Pino \textcolor{GammaDarkGreen}{\textsuperscript{5}}, 
    P.~Kornecki \textcolor{GammaDarkGreen}{\textsuperscript{6,7}},
    A.~Lamastra \textcolor{GammaDarkGreen}{\textsuperscript{8}}, 
    B.~Le Nagat Neher \textcolor{GammaDarkGreen}{\textsuperscript{9}},
    S.~Menon \textcolor{GammaDarkGreen}{\textsuperscript{8}},
    L.~Passos-Reis \textcolor{GammaDarkGreen}{\textsuperscript{5}},
    F.~Tombesi \textcolor{GammaDarkGreen}{\textsuperscript{8,10,11}}
    \onbehalf{for the CTAO collaboration.}}
	\newline\newline
    {\footnotesize
        \textsuperscript{\color{GammaDarkGreen}1}\institution{Université Paris Cité, CNRS, Astroparticule et Cosmologie, F-75013 Paris, France.}\newline
        \textsuperscript{\color{GammaDarkGreen}2}\institution{INAF, Istituto Nazionale di Astrofisica, Osservatorio Astronomico di Arcetri, Largo E. Fermi 5, 50125 Florence, Italy.}\newline
        \textsuperscript{\color{GammaDarkGreen}3}\institution{Institute for Astroparticle Physics, Karlsruhe Institute of Technology (KIT), 76131 Karlsruhe, Germany.}\newline
        \textsuperscript{\color{GammaDarkGreen}4}\institution{School of Physics, University of the Witwatersrand, 1 Jan Smuts Avenue, Braamfontein, Johannesburg, 2050, South Africa.}\newline
        \textsuperscript{\color{GammaDarkGreen}5}\institution{Instituto de Astronomia, Geofísica e Ciências Atmosféricas (IAG), Universidade de São Paulo, Rua do Matão 1226, São Paulo - SP, Brazil.}\newline
        \textsuperscript{\color{GammaDarkGreen}6}\institution{Instituto de Astrofísica de Andalucía-CSIC, Glorieta de la Astronomía s/n, 18008, Granada, Spain.}\newline
        \textsuperscript{\color{GammaDarkGreen}7}\institution{ Departamento de Astronomía, Universidad de Chile, Camino El Observatorio 1515, Las Condes, Santiago, Chile.}\newline
        \textsuperscript{\color{GammaDarkGreen}8}\institution{INAF, Istituto Nazionale di Astrofisica, Osservatorio Astronomico di Roma, Via Frascati 33, 00078 Monte Porzio Catone, Italy.}\newline
        \textsuperscript{\color{GammaDarkGreen}9}\institution{LUX, Observatoire de Paris, Université PSL, Sorbonne Université, CNRS, 92190 Meudon, France.}\newline
        \textsuperscript{\color{GammaDarkGreen}10}\institution{Physics Department, Tor Vergata University of Rome, Via della Ricerca Scientifica 1, 00133 Rome, Italy.}\newline
        \textsuperscript{\color{GammaDarkGreen}11}\institution{INFN - Rome Tor Vergata, Via della Ricerca Scientifica 1, 00133 Rome, Italy.} 
    }\\
}

\date{\today}
\newcommand{\website}{\href{https://plan.events.mpg.de/event/543/}{Proceedings of the 9th Heidelberg Gamma-Ray Symposium}} 

\begin{document}
\sansmath\maketitle
\thispagestyle{fancy}

\lettrineabstract{Seyfert galaxies represent a distinctive subclass of Active Galactic Nuclei and are emerging as compelling multi-messenger sources in the high-energy universe. They may accelerate cosmic rays to extreme energies, thereby producing both gamma rays and high-energy neutrinos. Notably, some of the nearest Seyfert galaxies, such as NGC 1068 and NGC 4151, have been identified among the brightest neutrino-emitting candidates by the IceCube Neutrino Observatory. The possibility of studying these objects with the Cherenkov Telescope Array Observatory (CTAO) in the very-high-energy domain represents a major opportunity to investigate the different cosmic-ray acceleration sites within Seyfert galaxies. These include star-forming regions, collimated radio jets, wide-angle outflows, and hot coronae, each associated with distinct multi-messenger signatures. In this contribution, we critically assess these environments and the underlying physical mechanisms, focusing on their observability with CTAO and their implications for high-energy neutrino production.}

\section{Introduction}

Seyfert galaxies are non-jetted Active Galactic Nuclei (AGNs) powered by accretion onto a supermassive black hole \cite{Padovani2017}. Their central engines are composed of a hot X-ray corona and an accretion disk radiating thermally in the optical-UV, all embedded within a parsec-scale infrared-emitting torus \cite{Urry-Padovani1995}. Despite possessing no relativistic jets, they can still feature other forms of feedback like mildly relativistic outflows and molecular winds while maintaining high bolometric luminosities.

In addition to AGN activity, many Seyferts also host active star-forming regions \cite{Gruppioni2013}. Such objects are often referred to as composite Seyfert-starburst systems.
Some Seyferts have been detected by Fermi-LAT in the GeV domain. Interestingly, some of them lie on the infrared-gamma-ray correlation, suggesting an origin of the gamma-ray emission at least partially connected to star formation, while others are clear outliers, suggesting a contribution from the AGN \cite{Ajello2020,Kornecki2025}.

Seyfert galaxies have recently emerged as one of the most promising classes of extragalactic multimessenger sources.
Over the past years, IceCube observations have provided compelling evidence for neutrino emission from the nearby Seyfert galaxy NGC 1068 \cite{IceCube_1068}. Follow-up observations have revealed additional excesses from other objects, including NGC 4151 and CGCG 420-015, while more recent population studies have identified other promising candidates, such as NGC 7469 \cite{IceCube2025b,IceCube2026_Sey}. These observations make Seyfert galaxies particularly interesting hotspots in the IceCube neutrino sky.

Observations in the very-high-energy domain (VHE, $E\geq 100$ GeV) have so far not detected emission from Seyfert galaxies \cite{HESS_Seyfert2026}. These non-detections in the TeV band could be due to their intrinsically low luminosity, requiring long exposures, or to absorption within the source environment. 
Nevertheless, gamma-ray upper limits, when combined with observed neutrino fluxes, provide direct constraints on the opacity of these sources \cite{HESS_Seyfert2026,MAGIC2019,MAGIC2025}.
This was particularly relevant in supporting the hidden-source scenario originally proposed by Berezinsky \cite{Berezinskii1981}.

The next-generation Cherenkov telescope array, CTAO \cite{cherenkov_telescope_array_observatory_2021_5499840}, will offer new opportunities to explore the VHE emission from these sources, probing the potential contribution of star-forming regions, AGN feedback, and gamma-ray-opaque accelerators.
Observations of Seyfert galaxies with CTAO represent a unique opportunity regardless of the outcome: a detection can constrain the properties of particle accelerators such as star forming regions and AGN outflows, while a non-detection can provide constraints on the environment hosting neutrino production.

\section{Particle acceleration sites in Seyfert galaxies}

Seyfert galaxies harbor several potential sites for particle acceleration and subsequent interactions leading to multimessenger radiation.

Starting from the largest scales, Seyferts can host highly star-forming regions in the form of circumnuclear starbursts (as in the case of NGC 4945 \cite{Henkel2018}) or large kiloparsec-scale star-forming rings (as in the case of NGC 1068 \cite{Rico-Villas2021}).
In these environments, cosmic rays are injected by violent sources such as supernova remnants, star clusters, and are subsequently transported throughout the medium. The conditions in star-forming environments might favor cosmic-ray confinement and interactions over escape. 
Such star-forming environments are dominated by far-infrared radiation fields, which can absorb photons above tens of TeV, while leaving these sources optically thin to TeV and sub-TeV radiation.

A second important acceleration site in these galaxies is provided by outflows, which can be driven either by star-forming activity or by AGN activity. The latter, in particular, can be observed at different spatial scales and through different tracers.
For example, molecular outflows \cite{Garcia-Burillo2014} and collimated radio jets \cite{Gallimore1996} are observed on scales ranging from approximately several tens of pc to a few kpc. Both types of outflows can develop shocks in which efficient diffusive shock acceleration can take place \cite{Lamastra2019,Peretti2026}.
Given their low compactness from the central engine, these outflows are not expected to be highly optically thick. However, they could still suffer gamma-gamma absorption due to the diffuse photon fields in the host galaxy (e.g., the far-infrared radiation field of the star-forming region).

At smaller scales, Seyferts might host ultrafast outflows (UFOs), where diffusive shock acceleration could be highly effective, potentially reaching the EeV domain \cite{Peretti2023UFO}. These structures can produce pronounced gamma-ray and neutrino emission \cite{LeNagat-Neher2026}. Given the pc and sub-pc scales of these fast winds, the optical radiation field of the accretion disk, as well as the infrared emission from the torus, might play an important role in absorbing TeV radiation.
Interestingly, failed winds could fall back towards the central engine, resulting in GeV-opaque, neutrino-bright sources \cite{Inoue_susumu_2022}.

Finally, particle acceleration can also occur in the immediate vicinity of the AGN, possibly within the hot corona \cite{Padovani2024a}. There, extremely high temperatures may make efficient diffusive shock acceleration challenging, but turbulence \cite{Fiorillo2024_Turb} and magnetic reconnection \cite{Fiorillo2024_Rec,Passos-Reis2026} could provide highly efficient alternatives, potentially limited only by energy losses.
Accelerated protons would encounter dense gas and photon fields, reaching calorimetric conditions where pp and p-$\gamma$ interactions can copiously produce gamma rays and neutrinos. In such inner regions, the intense AGN photon field can completely absorb and reprocess gamma-ray emission down to the MeV domain, producing a bright, gamma-ray-opaque neutrino source.

\section{Simulation process}

The open-source software Gammapy \cite{gammapy:2023} is the core library for high-level analysis of CTAO data. It allows for realistic simulations of future CTAO observations. For this contribution, we used the version 2.1 \cite{gammapy_team_2026_20432079} of Gammapy and the prod5 v0.1 \cite{cherenkov_telescope_array_observatory_2021_5499840} of CTAO instrument response functions. Two independent simulation and analysis pipelines were tested: 
\begin{itemize}
    \item \textbf{1D simulation of binned data}: The simulated dataset is composed of events binned in 37 bins logarithmically spaced from 20 GeV to 100 TeV. It contains so-called 'on events' within a 0.11° region centered around the source and 'off events' in regions symmetrically placed around the pointing position. The number of off regions and off events is used to estimate the background in the on region. 
    \item \textbf{3D simulations of events}: Each simulation provides an event list where every event has a reconstructed direction and energy between 20\,GeV and 100\,TeV. The events cover a $10^\circ\times10^\circ$ field centered on the pointing position, located $0.5^\circ$ away from NGC\,1068. The signal events are sampled from the model folded with the effective area, point spread function and energy dispersion, while the background events follow the instrumental background model.
\end{itemize}
For extra-galactic point-like sources such as Seyfert galaxies, these two  approaches are mostly equivalent and show very similar results when working on the results averaged out over a large number of simulations.

\paragraph{Templates:} The physical templates we investigated are the ones that predict observable fluxes in the VHE domain. These include fast AGN winds expanding at pc scales and star forming regions. They are summarized in the following :
\begin{itemize}
    \item Winds --- The AGN is assumed to be characterized by a successful wind impacting the torus and producing gamma rays via p-p interactions in a relatively transparent medium, while a failed wind falls back towards the central engine producing neutrinos in a gamma-opaque environment \cite{Inoue_susumu_2022}. 
    \item UFOs --- The outflow is postulated to be expanding up to the parsec scale. Gamma rays result mostly from pp interactions of high-energy protons and swept-up gas \cite{Peretti2023UFO}.
    \item Starburst 1 --- Cosmic rays are injected in a ring-like star forming region by accelerators such as supernova remnants and they produce gamma rays as a result of pp interactions \cite{Eichmann_2022}.
    \item Starburst 2 --- The starburst region is assumed to be a proton calorimeter and the gamma-ray flux is inferred from the $L_{\gamma}-L_{\rm IR}$ correlation \cite{Ajello_2023}. 
\end{itemize}

Among the templates discussed here, several were developed to explain and fit NGC 1068 observations. They can be adapted to other galaxies with Seyfert or starburst components. We extended our work to Seyfert galaxies detected by the Fermi Large Area Telescope (Fermi-LAT). To avoid building a new model for each source, we assumed, as a first approximation, that the models described above apply to any Seyfert galaxy, and to the starburst component in the case of composite objects. We used $\chi^2$ statistics to scale the latter models to Fermi-LAT flux points of each source and used the rescaled templates for our simulations.

\section{Results}

\subsection{A benchmark for the study of Seyfert galaxies: NGC 1068}

We first assess CTAO's capability to detect NGC 1068 using each template from the previous section independently. The 1D pipeline is used to create 500 datasets for each model. The average detection significances are given in Tab.~\ref{table:NGC_1068_LSTs_1D} and \ref{table:NGC_1068_1D} for 50, 100, and 150 hours of observation with 4 LSTs in the North and with the full northern array, respectively, using the IRFs \path{Prod5-North-40deg-AverageAz-4LSTs.18000s-v0.1.fits}~and~\path{Prod5-North-40deg-AverageAz-4LSTs09MSTs.18000s-v0.1.fits}.

\begin{table}[t!]
\centering
\resizebox{\linewidth}{!}{
\begin{tabular}{| l || c | c | c|}
\hline
\multicolumn{1}{|c||}{\multirow{2}{*}{Template}} &\multicolumn{3}{c|}{Exposure time}\\
\cline{2-4}
& 50 h & 100 h & 150 h \\
\hline \hline
Inoue+ 2022 (winds) & 8.34 $\pm$ 0.99 & 11.79 $\pm$ 0.98 & 14.41 $\pm$ 1.00 \\ 
Peretti+ 2023 (UFOs) & $<2\sigma$ &  $<2\sigma$ &  $<2\sigma$ \\
Eichmann+ 2022 (starburst 1) & $<2\sigma$ & 2.70 $\pm$ 1.01 & 3.25 $\pm$ 1.02 \\
Ajello+ 2023 (starburst 2) & 2.16 $\pm$ 0.97 & 3.11 $\pm$ 1.02 & 3.95 $\pm$ 1.01 \\
\hline
\end{tabular}
}
\caption{Average detection significance of NGC 1068 (in number of $\sigma$) with 4 LSTs for 500 simulations (1D pipeline).}
\label{table:NGC_1068_LSTs_1D}
\end{table}

\begin{table}[t!]
\centering
\resizebox{\linewidth}{!}{
\begin{tabular}{| l || c | c | c|}
\hline
\multicolumn{1}{|c||}{\multirow{2}{*}{Template}} &\multicolumn{3}{c|}{Exposure time}\\
\cline{2-4}
& 50 h & 100 h & 150 h \\
\hline \hline
Inoue+ 2022 (winds) & 10.91 $\pm$ 1.01 & 15.56 $\pm$ 1.04 & 18.91 $\pm$ 0.98 \\ 
Peretti+ 2023 (UFOs) & $<2\sigma$ & $<2\sigma$ & 2.25 $\pm$ 0.99 \\
Eichmann+ 2022 (starburst 1) & 2.56 $\pm$ 1.02 & 3.59 $\pm$ 1.00 & 4.30 $\pm$ 1.00 \\
Ajello+ 2023 (starburst 2) & 3.05 $\pm$ 1.00 & 4.25 $\pm$ 1.01 & 5.22 $\pm$ 1.00 \\
\hline
\end{tabular}
}
\caption{Average detection significance of NGC 1068 (in number of $\sigma$) with CTAO northern array for 500 simulations (1D pipeline).}
\label{table:NGC_1068_1D}
\end{table}

On the other hand, the 3D pipeline is more computationally expensive, limiting us to a hundred simulations. Although shared hyper-parameters (on region size, energy binning,...) are set identically in both pipelines, the techniques differ. This explains why the 3D analysis appears more optimistic while remaining broadly compatible. The results of the 3D pipeline for NGC 1068 are presented in Tab.~\ref{table:NGC_1068_3D}

\begin{table}[t!]
\centering
\resizebox{\linewidth}{!}{
\begin{tabular}{| l || c | c | c|}
\hline
\multicolumn{1}{|c||}{\multirow{2}{*}{Template}} &\multicolumn{3}{c|}{Exposure time}\\
\cline{2-4}
& 50 h & 100 h & 150 h \\
\hline \hline
Inoue+ 2022 (winds) & 11.93 $\pm$ 1.12 & 16.77 $\pm$ 1.11 & 20.47 $\pm$ 1.07 \\ 
Peretti+ 2023 (UFOs) & 2.28 $\pm$ 1.11 & 3.14 $\pm$ 1.09 & 3.75 $\pm$ 1.08 \\
Eichmann+ 2022 (starburst 1) & 3.58 $\pm$ 1.10 & 4.96 $\pm$ 1.13 & 5.93 $\pm$ 1.06 \\
Ajello+ 2023 (starburst 2) & 4.06 $\pm$ 1.11 & 5.66 $\pm$ 1.13 & 6.87 $\pm$ 0.98 \\
\hline
\end{tabular}
}
\caption{Average detection significance of NGC 1068 (in number of $\sigma$) with CTAO northern array for 100 simulations (3D pipeline).}
\label{table:NGC_1068_3D}
\end{table}

While the early configuration of CTAO North (4 LSTs) could already improve our knowledge of Seyfert galaxies with a detection of, or a hotspot from NGC 1068 according to some of the models (see Tab.~\ref{table:NGC_1068_LSTs_1D}), it is clear that medium-sized telescopes play a huge role in the detection of this source as can be seen in Tab.~\ref{table:NGC_1068_1D} and \ref{table:NGC_1068_3D}. Except for the template that assumes gamma-ray emission from the ultra-fast outflow only, the detection of the source in the CTAO energy range seems possible in 50 to 150 hours, which is achievable during CTAO operational lifetime.

\begin{figure}[t]
    \centering 
    \includegraphics[width=0.8\linewidth]{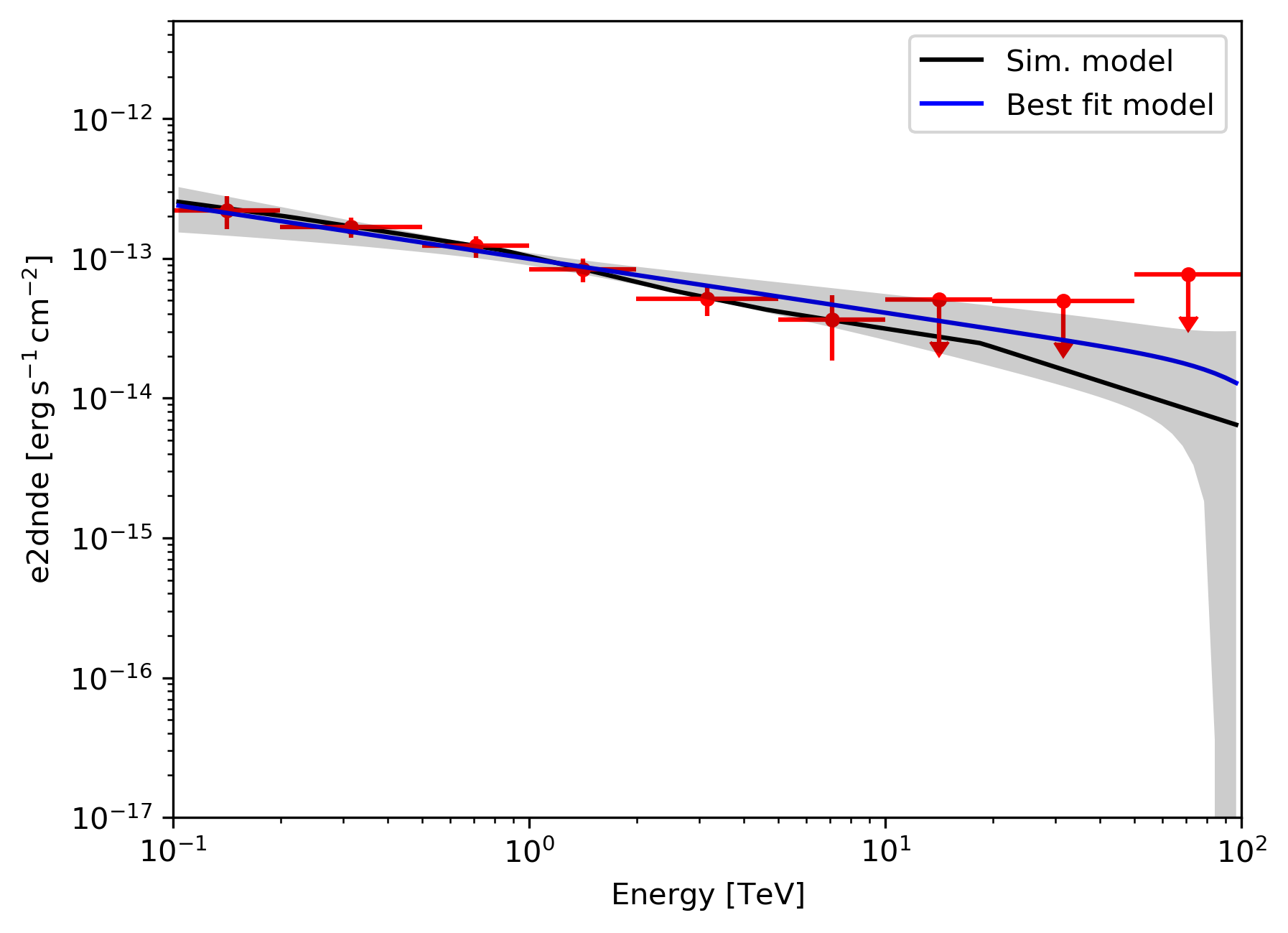}
    \caption{Fit of Ajello's model (starburst) simulated data with a power law.}
    \label{fig:spectra}
\end{figure}

Additionally, observations of sufficient duration enable us to reconstruct spectra and fit them with usual functional functions (Power Law, Log Parabola, ...) as illustrated in Fig.~\ref{fig:spectra}.

\subsection{Extension to other Seyfert galaxies}

Only three Seyfert galaxies have been formally detected by the LAT: NGC 1068, NGC 4945 and the Circinus galaxy. All of them also exhibit star-forming regions. NGC 4151 has also been discussed as a potential LAT source (e.g. in \cite{peretti2025gammarayemissionseyfertgalaxy}), although the association is not official in the 4FGL catalog due to a nearby blazar located at an angular distance of $\sim 0.08^{\circ}$, whose emission cannot be spatially separated by the LAT from the one of NGC 4151. However, it remains a very compelling source for our study because of its neutrino connection. We thus assumed in this study that the Fermi detected emission at low energy is coming from this source. NGC 4151 does not display any starburst region so only the wind templates have been tested \cite{Inoue_susumu_2022,Peretti2023UFO}. None of these models yield a significant detection, even with a simulated observation time of 300 hours. The other three sources are composite Seyfert-starburst objects. For each model, we tested several observation times and present the results in Tab.~\ref{table:simu_all_sources}. Circinus and NGC 4945 are located in the southern sky and were simulated with the following IRFs: \path{Prod5-South-40deg-AverageAz-14MSTs.18000s-v0.1.fits}, as the use of SSTs did not improve our results.

\begin{table}
\scriptsize
\resizebox{\linewidth}{!}{
\begin{tabular}{|l || c | c | c|}
\hline
 &\multicolumn{3}{c|}{Template}\\
\cline{2-4}
Source & \vtop{\hbox{\strut Inoue+ 2022}\hbox{\strut  \hspace{2mm} (Winds)}} & \vtop{\hbox{\strut Eichmann+ 2022}\hbox{\strut \hspace{3mm} (starburst 1)}} & \vtop{\hbox{\strut Ajello+ 2023}\hbox{\strut \hspace{1mm} (starburst 2)}} \\
\hline \hline
NGC 4945 & 50 h & 50 h & 50 h \\
Circinus & 50 h & 150 h & 100 h \\
NGC 1068 & 50 h & $\sim$ 180 h & 150 h \\ 
\hline
\end{tabular}
}
\caption{Exposure time needed to reach at least 5 $\sigma$ significance level with each template and with the 1D pipeline.}
\label{table:simu_all_sources}
\end{table}

According to these models, a total of 300–400 hours of CTAO observations would be enough to detect all three sources, which could be accommodated by a CTAO Key Science Project. However, due to computational constraints, simulations used fixed exposure times (e.g., 50h, 100h), so the $5\sigma$ exposure times in Tab.~\ref{table:simu_all_sources} are slightly overestimated in some cases. The UFO model \cite{Peretti2023UFO} is the only one that fails to detect NGC 1068 on a realistic timescale. The rescaled model predicts detectable $\gamma$-ray signals from NGC 4945 and Circinus, yet no UFOs were observed in these sources. Furthermore, the  rescaling neglects AGN inclination, star-formation rates, and available wind power, which could be addressed with mixed AGN+starburst and/or source-specific models.

\section{Conclusions and outlook}

Seyfert galaxies have emerged in the recent years as compelling candidates for particle acceleration and are among the hottest spots in the neutrino sky. Thus, observing them in all wavelength represents a major opportunity to disentangle particle acceleration sites in Seyfert-starburst composites, as well as deepening our knowledge of extreme accelerators. 

We performed simulations of CTAO observations of known Seyfert galaxies or Seyfert-starburst composites to assess the detectability of such objects. Under three of the four models tested, the three brightest Seyfert galaxies detected by Fermi-LAT are expected to be detected at even higher energies within a total CTAO exposure time of the order of 300 to 400 hours. New multi-messenger observations of Seyfert galaxies are also anticipated in the next decade with IceCube-Gen2, KM3NeT, and COSI. CTAO observations will thus help build a more complete picture of these sources.

\section{Acknowledgments}

This work benefited from the support of the project COCOA-NuGETs ANR-23-CE31-0026 of the French National Research Agency (ANR). This work made use of Gammapy \cite{gammapy:2023}, a community-developed Python package. The Gammapy team acknowledges all Gammapy past and current contributors, as well as all contributors of the main Gammapy dependency libraries: \href{https://numpy.org/}{NumPy}, \href{https://scipy.org/}{SciPy}, \href{http://www.astropy.org}{Astropy}, \href{https://astropy-regions.readthedocs.io/}{Astropy Regions}, \href{https://scikit-hep.org/iminuit/}{iminuit}, \href{https://matplotlib.org/}{Matplotlib}. This work was conducted within the CTAO Consortium. We gratefully acknowledge financial support from the agencies and organizations listed \href{https://www.ctao.org/for-scientists/library/acknowledgments/}{here}.

\printbibliography[title={References}]

@article{Ajello_2023,
doi = {10.3847/2041-8213/acf296},
url = {https://doi.org/10.3847/2041-8213/acf296},
year = {2023},
month = {sep},
publisher = {The American Astronomical Society},
volume = {954},
number = {2},
pages = {L49},
author = {Ajello, Marco and Murase, Kohta and McDaniel, Alex},
title = {Disentangling the Hadronic Components in NGC 1068},
journal = {The Astrophysical Journal Letters}
}

@article{Eichmann_2022,
   title={Solving the Multimessenger Puzzle of the AGN-starburst Composite Galaxy NGC 1068},
   volume={939},
   ISSN={1538-4357},
   url={http://dx.doi.org/10.3847/1538-4357/ac9588},
   DOI={10.3847/1538-4357/ac9588},
   number={1},
   journal={The Astrophysical Journal},
   publisher={American Astronomical Society},
   author={Eichmann, Björn and Oikonomou, Foteini and Salvatore, Silvia and Dettmar, Ralf-Jürgen and Tjus, Julia Becker},
   year={2022},
   month=Nov, pages={43} }

@article{gammapy:2023,
 author = {{Donath}, Axel and {Terrier}, R\'egis and {Remy}, Quentin and {Sinha}, Atreyee and {Nigro}, Cosimo and
 {Pintore}, Fabio and {Kh\'elifi}, Bruno and {Olivera-Nieto}, Laura and {Ruiz}, Jose Enrique and
 {Br\"ugge}, Kai and {Linhoff}, Maximilian and {Contreras}, Jose Luis and {Acero}, Fabio and
 {Aguasca-Cabot}, Arnau and {Berge}, David and {Bhattacharjee}, Pooja and {Buchner}, Johannes and
 {Boisson}, Catherine and {Carreto Fidalgo}, David and {Chen}, Andrew and {de Bony de Lavergne}, Mathieu and
 {de Miranda Cardoso}, Jos\'e Vinicius and {Deil}, Christoph and {F\"u\ss{}ling}, Matthias and
 {Funk}, Stefan and {Giunti}, Luca and {Hinton}, Jim and {Jouvin}, L\'ea and {King}, Johannes and
 {Lefaucheur}, Julien and {Lemoine-Goumard}, Marianne and {Lenain}, Jean-Philippe and {L\'opez-Coto}, Rub\'en
 and {Mohrmann}, Lars and {Morcuende}, Daniel and {Panny}, Sebastian and {Regeard}, Maxime and {Saha}, Lab
 and {Siejkowski}, Hubert and {Siemiginowska}, Aneta and {Sip"ocz}, Brigitta M. and {Unbehaun}, Tim
 and {van Eldik}, Christopher and {Vuillaume}, Thomas and {Zanin}, Roberta},
 title = {Gammapy: A Python package for gamma-ray astronomy},
 DOI= "10.1051/0004-6361/202346488",
 url= "https://doi.org/10.1051/0004-6361/202346488",
 journal = {A\&A},
 year = 2023,
 volume = 678,
 pages = "A157",
 }

@software{gammapy_team_2026_20432079,
  author       = {{Gammapy team} and
                  Fabio Acero and
                  Kush Agarwal and
                  Arnau Aguasca-Cabot and
                  Tora T.H. Arnesen and
                  Ebraam Ashraf and
                  Y. Emre Bahar and
                  Tomas Bylund and
                  Marie-Sophie Carrasco and
                  Alexander Cerviño Cortínez and
                  Pratham Chaudhary and
                  Yaocheng Chen and
                  Axel Donath and
                  Anshita Dubey and
                  Katharina Egg and
                  Kirsty Feijen and
                  Claudio Galelli and
                  Lea Heckmann and
                  Basmala Hekal and
                  Bruno Khélifi and
                  Maximilian Linhoff and
                  Daniel Morcuende and
                  Mireia Nievas Rosillo and
                  Natthan Pigoux and
                  Pierre Pichard and
                  Fabio Pintore and
                  Maxime Regeard and
                  Quentin Remy and
                  Leander Schlegel and
                  Atreyee Sinha and
                  Régis Terrier},
  title        = {Gammapy: Python toolbox for gamma-ray astronomy},
  month        = may,
  year         = 2026,
  publisher    = {Zenodo},
  version      = {v2.1},
  doi          = {10.5281/zenodo.20432079},
  url          = {https://doi.org/10.5281/zenodo.20432079},
}

@dataset{cherenkov_telescope_array_observatory_2021_5499840,
  author       = {Cherenkov Telescope Array Observatory and
                  Cherenkov Telescope Array Consortium},
  title        = {CTAO Instrument Response Functions - prod5 version
                   v0.1
                  },
  month        = sep,
  year         = 2021,
  publisher    = {Zenodo},
  version      = {v0.1},
  doi          = {10.5281/zenodo.5499840},
  url          = {https://doi.org/10.5281/zenodo.5499840},
}

@ARTICLE{peretti2025gammarayemissionseyfertgalaxy,
       author = {{Peretti}, E. and {Peron}, G. and {Tombesi}, F. and {Lamastra}, A. and {Saturni}, F.~G. and {Cerruti}, M. and {Ahlers}, M.},
        title = "{Gamma-ray emission from the Seyfert galaxy NGC 4151: multi-messenger implications for ultra-fast outflows}",
      journal = {\jcap},
         year = 2025,
        month = jul,
       volume = {2025},
       number = {7},
          eid = {013},
        pages = {013},
          doi = {10.1088/1475-7516/2025/07/013},
archivePrefix = {arXiv},
       eprint = {2303.03298},
 primaryClass = {astro-ph.HE},
       adsurl = {https://scixplorer.org/abs/2025JCAP...07..013P}
}

@ARTICLE{Garcia-Burillo2014,
       author = {{Garc{\'\i}a-Burillo}, S. and {Combes}, F. and {Usero}, A. and {Aalto}, S. and {Krips}, M. and {Viti}, S. and {Alonso-Herrero}, A. and {Hunt}, L.~K. and {Schinnerer}, E. and {Baker}, A.~J. and {Boone}, F. and {Casasola}, V. and {Colina}, L. and {Costagliola}, F. and {Eckart}, A. and {Fuente}, A. and {Henkel}, C. and {Labiano}, A. and {Mart{\'\i}n}, S. and {M{\'a}rquez}, I. and {Muller}, S. and {Planesas}, P. and {Ramos Almeida}, C. and {Spaans}, M. and {Tacconi}, L.~J. and {van der Werf}, P.~P.},
        title = "{Molecular line emission in NGC 1068 imaged with ALMA. I. An AGN-driven outflow in the dense molecular gas}",
      journal = {\aap},
         year = 2014,
        month = jul,
       volume = {567},
          eid = {A125},
        pages = {A125},
          doi = {10.1051/0004-6361/201423843},
archivePrefix = {arXiv},
       eprint = {1405.7706},
 primaryClass = {astro-ph.GA},
       adsurl = {https://ui.adsabs.harvard.edu/abs/2014A&A...567A.125G}
}

@ARTICLE{Rico-Villas2021,
       author = {{Rico-Villas}, F. and {Mart{\'\i}n-Pintado}, J. and {Gonz{\'a}lez-Alfonso}, E. and {Rivilla}, V.~M. and {Mart{\'\i}n}, S. and {Garc{\'\i}a-Burillo}, S. and {Jim{\'e}nez-Serra}, I. and {S{\'a}nchez-Garc{\'\i}a}, M.},
        title = "{Vibrationally excited HC$_{3}$N emission in NGC 1068: tracing the recent star formation in the starburst ring}",
      journal = {\mnras},
         year = 2021,
        month = apr,
       volume = {502},
       number = {2},
        pages = {3021-3034},
          doi = {10.1093/mnras/stab197},
archivePrefix = {arXiv},
       eprint = {2008.03693},
 primaryClass = {astro-ph.GA},
       adsurl = {https://scixplorer.org/abs/2021MNRAS.502.3021R}
}

@ARTICLE{Henkel2018,
       author = {{Henkel}, C. and {M{\"u}hle}, S. and {Bendo}, G. and {J{\'o}zsa}, G.~I.~G. and {Gong}, Y. and {Viti}, S. and {Aalto}, S. and {Combes}, F. and {Garc{\'\i}a-Burillo}, S. and {Hunt}, L.~K. and et al.},
        title = "{Molecular line emission in NGC 4945, imaged with ALMA}",
      journal = {\aap},
         year = 2018,
        month = jul,
       volume = {615},
          eid = {A155},
        pages = {A155},
          doi = {10.1051/0004-6361/201732174},
archivePrefix = {arXiv},
       eprint = {1802.09852},
 primaryClass = {astro-ph.GA},
       adsurl = {https://scixplorer.org/abs/2018A&A...615A.155H}
}

@ARTICLE{Gallimore1996,
       author = {{Gallimore}, J.~F. and {Baum}, S.~A. and {O'Dea}, C.~P. and {Pedlar}, A.},
        title = "{The Subarcsecond Radio Structure in NGC 1068. I. Observations and Results}",
      journal = {\apj},
         year = 1996,
        month = feb,
       volume = {458},
        pages = {136},
          doi = {10.1086/176798},
       adsurl = {https://ui.adsabs.harvard.edu/abs/1996ApJ...458..136G}
}

@ARTICLE{Lamastra2019,
       author = {{Lamastra}, Alessandra and {Tavecchio}, Fabrizio and {Romano}, Patrizia and {Landoni}, Marco and {Vercellone}, Stefano},
        title = "{Unveiling the origin of the gamma-ray emission in NGC 1068 with the Cherenkov Telescope Array}",
      journal = {Astroparticle Physics},
         year = 2019,
        month = nov,
       volume = {112},
        pages = {16-23},
          doi = {10.1016/j.astropartphys.2019.04.003},
archivePrefix = {arXiv},
       eprint = {1904.06918},
 primaryClass = {astro-ph.HE},
       adsurl = {https://ui.adsabs.harvard.edu/abs/2019APh...112...16L}
}

@ARTICLE{Peretti2026,
       author = {{Peretti}, E. and {Amato}, E. and {Cerri}, S.~S. and {Morlino}, G. and {Pullano}, L.~P. and {Recchia}, S.},
        title = "{Particle acceleration at recollimation shocks in subrelativistic jets: A model for jets in Seyfert galaxies, microquasars, and protostellar systems}",
      journal = {\aap},
         year = 2026,
        month = aug,
       volume = {712},
          eid = {A228},
        pages = {A228},
          doi = {10.1051/0004-6361/202659918},
archivePrefix = {arXiv},
       eprint = {2603.16647},
 primaryClass = {astro-ph.HE},
       adsurl = {https://ui.adsabs.harvard.edu/abs/2026A&A...712A.228P}
}

@ARTICLE{Inoue_susumu_2022,
       author = {{Inoue}, Susumu and {Cerruti}, Matteo and {Murase}, Kohta and {Liu}, Ruo-Yu},
        title = "{High-energy neutrinos and gamma rays from winds and tori in active galactic nuclei}",
      journal = {arXiv e-prints},
         year = 2022,
        month = jul,
          eid = {arXiv:2207.02097},
        pages = {arXiv:2207.02097},
          doi = {10.48550/arXiv.2207.02097},
archivePrefix = {arXiv},
       eprint = {2207.02097},
 primaryClass = {astro-ph.HE},
       adsurl = {https://ui.adsabs.harvard.edu/abs/2022arXiv220702097I}
}

@ARTICLE{Peretti2023UFO,
       author = {{Peretti}, Enrico and {Lamastra}, Alessandra and {Saturni}, Francesco Gabriele and {Ahlers}, Markus and {Blasi}, Pasquale and {Morlino}, Giovanni and {Cristofari}, Pierre},
        title = "{Diffusive shock acceleration at EeV and associated multimessenger flux from ultra-fast outflows driven by active galactic nuclei}",
      journal = {\mnras},
         year = 2023,
        month = nov,
       volume = {526},
       number = {1},
        pages = {181-192},
          doi = {10.1093/mnras/stad2740},
archivePrefix = {arXiv},
       eprint = {2301.13689},
 primaryClass = {astro-ph.HE},
       adsurl = {https://ui.adsabs.harvard.edu/abs/2023MNRAS.526..181P}
}

@ARTICLE{LeNagat-Neher2026,
       author = {{Le Nagat Neher}, B. and {Peretti}, E. and {Cristofari}, P. and {Zech}, A.},
        title = "{Very high-energy gamma rays from ultra-fast outflows}",
      journal = {\aap},
         year = 2026,
        month = may,
       volume = {709},
          eid = {A91},
        pages = {A91},
          doi = {10.1051/0004-6361/202557908},
archivePrefix = {arXiv},
       eprint = {2603.08701},
 primaryClass = {astro-ph.HE},
       adsurl = {https://ui.adsabs.harvard.edu/abs/2026A&A...709A..91L}
}

@ARTICLE{Padovani2024a,
       author = {{Padovani}, P. and {Resconi}, E. and {Ajello}, M. and {Bellenghi}, C. and {Bianchi}, S. and {Blasi}, P. and {Huang}, K.-Y. and {Gabici}, S. and {G{\'a}mez Rosas}, V. and {Niederhausen}, H. and et al.},
        title = "{High-energy neutrinos from the vicinity of the supermassive black hole in NGC 1068}",
      journal = {Nature Astronomy},
         year = 2024,
        month = sep,
       volume = {8},
        pages = {1077-1087},
          doi = {10.1038/s41550-024-02339-z},
archivePrefix = {arXiv},
       eprint = {2405.20146},
 primaryClass = {astro-ph.HE},
       adsurl = {https://ui.adsabs.harvard.edu/abs/2024NatAs...8.1077P}
}

@ARTICLE{Fiorillo2024_Rec,
       author = {{Fiorillo}, Damiano F.~G. and {Petropoulou}, Maria and {Comisso}, Luca and {Peretti}, Enrico and {Sironi}, Lorenzo},
        title = "{TeV Neutrinos and Hard X-Rays from Relativistic Reconnection in the Corona of NGC 1068}",
      journal = {\apjl},
         year = 2024,
        month = jan,
       volume = {961},
       number = {1},
          eid = {L14},
        pages = {L14},
          doi = {10.3847/2041-8213/ad192b},
archivePrefix = {arXiv},
       eprint = {2310.18254},
 primaryClass = {astro-ph.HE},
       adsurl = {https://ui.adsabs.harvard.edu/abs/2024ApJ...961L..14F}
}

@ARTICLE{Fiorillo2024_Turb,
       author = {{Fiorillo}, Damiano F.~G. and {Comisso}, Luca and {Peretti}, Enrico and {Petropoulou}, Maria and {Sironi}, Lorenzo},
        title = "{A Magnetized Strongly Turbulent Corona as the Source of Neutrinos from NGC 1068}",
      journal = {\apj},
         year = 2024,
        month = oct,
       volume = {974},
       number = {1},
          eid = {75},
        pages = {75},
          doi = {10.3847/1538-4357/ad7021},
archivePrefix = {arXiv},
       eprint = {2407.01678},
 primaryClass = {astro-ph.HE},
       adsurl = {https://ui.adsabs.harvard.edu/abs/2024ApJ...974...75F}
}

@ARTICLE{Passos-Reis2026,
       author = {{Passos-Reis}, Luana and {de Gouveia Dal Pino}, Elisabete M. and {Rodr{\'\i}guez-Ram{\'\i}rez}, Juan C. and {Vicentin}, Giovani H.},
        title = "{A Turbulence-Driven Magnetic Reconnection Model for the High-Energy Neutrino Emission from NGC 1068}",
      journal = {arXiv e-prints},
         year = 2026,
        month = apr,
          eid = {arXiv:2604.10847},
        pages = {arXiv:2604.10847},
          doi = {10.48550/arXiv.2604.10847},
archivePrefix = {arXiv},
       eprint = {2604.10847},
 primaryClass = {astro-ph.HE},
       adsurl = {https://ui.adsabs.harvard.edu/abs/2026arXiv260410847P}
}

@ARTICLE{Urry-Padovani1995,
       author = {{Urry}, C. Megan and {Padovani}, Paolo},
        title = "{Unified Schemes for Radio-Loud Active Galactic Nuclei}",
      journal = {\pasp},
         year = 1995,
        month = sep,
       volume = {107},
        pages = {803},
          doi = {10.1086/133630},
archivePrefix = {arXiv},
       eprint = {astro-ph/9506063},
 primaryClass = {astro-ph},
       adsurl = {https://ui.adsabs.harvard.edu/abs/1995PASP..107..803U}
}

@ARTICLE{Padovani2017,
       author = {{Padovani}, Paolo},
        title = "{On the two main classes of active galactic nuclei}",
      journal = {Nature Astronomy},
         year = 2017,
        month = aug,
       volume = {1},
          eid = {0194},
        pages = {0194},
          doi = {10.1038/s41550-017-0194},
archivePrefix = {arXiv},
       eprint = {1707.08069},
 primaryClass = {astro-ph.GA},
       adsurl = {https://ui.adsabs.harvard.edu/abs/2017NatAs...1E.194P}
}

@ARTICLE{Gruppioni2013,
       author = {{Gruppioni}, C. and {Pozzi}, F. and {Rodighiero}, G. and {Delvecchio}, I. and {Berta}, S. and {Pozzetti}, L. and {Zamorani}, G. and {Andreani}, P. and {Cimatti}, A. and {Ilbert}, O. and et al.},
        title = "{The Herschel PEP/HerMES luminosity function - I. Probing the evolution of PACS selected Galaxies to z $\simeq$ 4}",
      journal = {\mnras},
         year = 2013,
        month = jun,
       volume = {432},
       number = {1},
        pages = {23-52},
          doi = {10.1093/mnras/stt308},
archivePrefix = {arXiv},
       eprint = {1302.5209},
 primaryClass = {astro-ph.CO},
       adsurl = {https://scixplorer.org/abs/2013MNRAS.432...23G}
}

@ARTICLE{Ajello2020,
       author = {{Ajello}, M. and {Di Mauro}, M. and {Paliya}, V.~S. and {Garrappa}, S.},
        title = "{The {\ensuremath{\gamma}}-Ray Emission of Star-forming Galaxies}",
      journal = {\apj},
         year = 2020,
        month = may,
       volume = {894},
       number = {2},
          eid = {88},
        pages = {88},
          doi = {10.3847/1538-4357/ab86a6},
archivePrefix = {arXiv},
       eprint = {2003.05493},
 primaryClass = {astro-ph.GA},
       adsurl = {https://ui.adsabs.harvard.edu/abs/2020ApJ...894...88A}
}

@ARTICLE{Kornecki2025,
       author = {{Kornecki}, P. and {Biteau}, J. and {Boisson}, C. and {Cristofari}, P.},
        title = "{Hunting star forming galaxies in the gamma-ray domain}",
      journal = {\aap},
         year = 2025,
        month = jul,
       volume = {699},
          eid = {A43},
        pages = {A43},
          doi = {10.1051/0004-6361/202453181},
archivePrefix = {arXiv},
       eprint = {2504.17024},
 primaryClass = {astro-ph.HE},
       adsurl = {https://ui.adsabs.harvard.edu/abs/2025A&A...699A..43K}
}

@ARTICLE{IceCube_1068,
       author = {{IceCube Collaboration} and {Abbasi}, R. and {Ackermann}, M. and {Adams}, J. and {Aguilar}, J.~A. and {Ahlers}, M. and {Ahrens}, M. and {Alameddine}, J.~M. and {Alispach}, C. and {Alves}, Jr., A.~A. and {Amin}, N.~M. and {Andeen}, K. and {Anderson}, T. and {Anton}, G. and {Arg{\"u}elles}, C. and {Ashida}, Y. and {Axani}, S. and {Bai}, X. and {Balagopal}, A.~V. and {Barbano}, V.~A. and {Barwick}, S.~W. and {Bastian}, B. and {Basu}, V. and {Baur}, S. and {Bay}, R. and {Beatty}, J.~J. and {Becker}, K.-H. and {Becker Tjus}, J. and {Bellenghi}, C. and {Benzvi}, S. and {Berley}, D. and {Bernardini}, E. and {Besson}, D.~Z. and {Binder}, G. and {Bindig}, D. and {Blaufuss}, E. and {Blot}, S. and {Boddenberg}, M. and {Bontempo}, F. and {Borowka}, J. and {B{\"o}ser}, S. and {Botner}, O. and {B{\"o}ttcher}, J. and {Bourbeau}, E. and {Bradascio}, F. and {Braun}, J. and {Brinson}, B. and {Bron}, S. and {Brostean-Kaiser}, J. and {Browne}, S. and {Burgman}, A. and {Burley}, R.~T. and {Busse}, R.~S. and {Campana}, M.~A. and {Carnie-Bronca}, E.~G. and {Chen}, C. and {Chen}, Z. and {Chirkin}, D. and {Choi}, K. and {Clark}, B.~A. and {Clark}, K. and {Classen}, L. and {Coleman}, A. and {Collin}, G.~H. and {Conrad}, J.~M. and {Coppin}, P. and {Correa}, P. and {Cowen}, D.~F. and {Cross}, R. and {Dappen}, C. and {Dave}, P. and {de Clercq}, C. and {Delaunay}, J.~J. and {Delgado L{\'o}pez}, D. and {Dembinski}, H. and {Deoskar}, K. and {Desai}, A. and {Desiati}, P. and {de Vries}, K.~D. and {de Wasseige}, G. and {de With}, M. and {Deyoung}, T. and {Diaz}, A. and {D{\'\i}az-V{\'e}lez}, J.~C. and {Dittmer}, M. and {Dujmovic}, H. and {Dunkman}, M. and {Duvernois}, M.~A. and {Dvorak}, E. and {Ehrhardt}, T. and {Eller}, P. and {Engel}, R. and {Erpenbeck}, H. and {Evans}, J. and {Evenson}, P.~A. and {Fan}, K.~L. and {Fazely}, A.~R. and {Fedynitch}, A. and {Feigl}, N. and {Fiedlschuster}, S. and {Fienberg}, A.~T. and {Filimonov}, K. and {Finley}, C. and {Fischer}, L. and {Fox}, D. and {Franckowiak}, A. and {Friedman}, E. and {Fritz}, A. and {F{\"u}rst}, P. and {Gaisser}, T.~K. and {Gallagher}, J. and {Ganster}, E. and {Garcia}, A. and {Garrappa}, S. and {Gerhardt}, L. and {Ghadimi}, A. and {Glaser}, C. and {Glauch}, T. and {Gl{\"u}senkamp}, T. and {Goldschmidt}, A. and {Gonzalez}, J.~G. and {Goswami}, S. and {Grant}, D. and {Gr{\'e}goire}, T. and {Griswold}, S. and {G{\"u}nther}, C. and {Gutjahr}, P. and {Haack}, C. and {Hallgren}, A. and {Halliday}, R. and {Halve}, L. and {Halzen}, F. and {Hanson}, M. Ha Minh K. and {Hardin}, J. and {Harnisch}, A.~A. and {Haungs}, A. and {Hebecker}, D. and {Helbing}, K. and {Henningsen}, F. and {Hettinger}, E.~C. and {Hickford}, S. and {Hignight}, J. and {Hill}, C. and {Hill}, G.~C. and {Hoffman}, K.~D. and {Hoffmann}, R. and {Hokanson-Fasig}, B. and {Hoshina}, K. and {Huang}, F. and {Huber}, M. and {Huber}, T. and {Hultqvist}, K. and {H{\"u}nnefeld}, M. and {Hussain}, R. and {Hymon}, K. and {in}, S. and {Iovine}, N. and {Ishihara}, A. and {Jansson}, M. and {Japaridze}, G.~S. and {Jeong}, M. and {Jin}, M. and {Jones}, B.~J.~P. and {Kang}, D. and {Kang}, W. and {Kang}, X. and {Kappes}, A. and {Kappesser}, D. and {Kardum}, L. and {Karg}, T. and {Karl}, M. and {Karle}, A. and {Katz}, U. and {Kauer}, M. and {Kellermann}, M. and {Kelley}, J.~L. and {Kheirandish}, A. and {Kin}, K. and {Kintscher}, T. and {Kiryluk}, J. and {Klein}, S.~R. and {Koirala}, R. and {Kolanoski}, H. and {Kontrimas}, T. and {K{\"o}pke}, L. and {Kopper}, C. and {Kopper}, S. and {Koskinen}, D.~J. and {Koundal}, P. and {Kovacevich}, M. and {Kowalski}, M. and {Kozynets}, T. and {Kun}, E. and {Kurahashi}, N. and {Lad}, N. and {Lagunas Gualda}, C. and {Lanfranchi}, J.~L. and {Larson}, M.~J. and {Lauber}, F. and {Lazar}, J.~P.},
        title = "{Evidence for neutrino emission from the nearby active galaxy NGC 1068}",
      journal = {Science},
         year = 2022,
        month = nov,
       volume = {378},
       number = {6619},
        pages = {538-543},
          doi = {10.1126/science.abg3395},
archivePrefix = {arXiv},
       eprint = {2211.09972},
 primaryClass = {astro-ph.HE},
       adsurl = {https://ui.adsabs.harvard.edu/abs/2022Sci...378..538I}
}

@ARTICLE{IceCube2025b,
       author = {{Abbasi}, R. and {Ackermann}, M. and {Adams}, J. and {Agarwalla}, S.~K. and {Aguilar}, J.~A. and {Ahlers}, M. and {Alameddine}, J.~M. and {Amin}, N.~M. and {Andeen}, K. and {Arg{\"u}elles}, C. and et al.},
        title = "{IceCube Search for Neutrino Emission from X-Ray Bright Seyfert Galaxies}",
      journal = {\apj},
         year = 2025,
        month = jul,
       volume = {988},
       number = {1},
          eid = {141},
        pages = {141},
          doi = {10.3847/1538-4357/addd05},
archivePrefix = {arXiv},
       eprint = {2406.07601},
 primaryClass = {astro-ph.HE},
       adsurl = {https://ui.adsabs.harvard.edu/abs/2025ApJ...988..141A}
}

@ARTICLE{MAGIC2019,
       author = {{Acciari}, V.~A. and {Ansoldi}, S. and {Antonelli}, L.~A. and {Arbet Engels}, A. and {Baack}, D. and {Babi{\'c}}, A. and {Banerjee}, B. and {Barres de Almeida}, U. and {Barrio}, J.~A. and {Becerra Gonz{\'a}lez}, J. and et al.},
        title = "{Constraints on Gamma-Ray and Neutrino Emission from NGC 1068 with the MAGIC Telescopes}",
      journal = {\apj},
         year = 2019,
        month = oct,
       volume = {883},
       number = {2},
          eid = {135},
        pages = {135},
          doi = {10.3847/1538-4357/ab3a51},
archivePrefix = {arXiv},
       eprint = {1906.10954},
 primaryClass = {astro-ph.HE},
       adsurl = {https://ui.adsabs.harvard.edu/abs/2019ApJ...883..135A}
}

@ARTICLE{MAGIC2025,
       author = {{Abe}, K. and {Abe}, S. and {Abhir}, J. and {Abhishek}, A. and {Acciari}, V.~A. and {Aguasca-Cabot}, A. and {Agudo}, I. and {Aniello}, T. and {Ansoldi}, S. and {Antonelli}, L.~A. and et al.},
        title = "{Very high energy observations of the Seyfert galaxy NGC 4151 with MAGIC: Indication of another gamma-ray obscured candidate neutrino source}",
      journal = {\aap},
         year = 2025,
        month = oct,
       volume = {702},
          eid = {A38},
        pages = {A38},
          doi = {10.1051/0004-6361/202554723},
archivePrefix = {arXiv},
       eprint = {2507.16527},
 primaryClass = {astro-ph.HE},
       adsurl = {https://ui.adsabs.harvard.edu/abs/2025A&A...702A..38A}
}

@ARTICLE{HESS_Seyfert2026,
       author = {{H.~E.~S.~S. Collaboration} and {Acharyya}, A. and {Aharonian}, F. and {Ashkar}, H. and {Backes}, M. and {Barbosa Martins}, V. and {Batzofin}, R. and {Becherini}, Y. and {Berge}, D. and {B{\"o}ttcher}, M. and et al.},
        title = "{H.E.S.S. observations of composite Seyfert-starburst galaxies}",
      journal = {\aap},
         year = 2026,
        month = may,
       volume = {709},
          eid = {A138},
        pages = {A138},
          doi = {10.1051/0004-6361/202555824},
archivePrefix = {arXiv},
       eprint = {2603.21912},
 primaryClass = {astro-ph.HE},
       adsurl = {https://ui.adsabs.harvard.edu/abs/2026A&A...709A.138H}
}

@ARTICLE{Berezinskii1981,
       author = {{Berezinskii}, V.~S. and {Ginzburg}, V.~L.},
        title = "{On high-energy neutrino radiation of quasars and active galactic nuclei}",
      journal = {\mnras},
         year = 1981,
        month = jan,
       volume = {194},
        pages = {3-14},
          doi = {10.1093/mnras/194.1.3},
       adsurl = {https://ui.adsabs.harvard.edu/abs/1981MNRAS.194....3B}
}

\end{document}